\documentclass{article}
\usepackage{graphicx} 
\usepackage{docmute}
\usepackage{titlesec}
\usepackage{amsmath}
\usepackage{caption}
\usepackage{subcaption}
\usepackage[numbers,sort&compress]{natbib}
\usepackage[hidelinks]{hyperref}
\usepackage{lineno}

\usepackage{newtxtext,newtxmath} 

\usepackage{bm}
\usepackage{authblk}

\title{\textbf{Magnetic Field-Dependent Ultrafast Control of an Antiferromagnet}}
\author[1,2*]{Abeer Arora}
\author[3]{Yoav Will Windsor}
\author[1,$\dagger$]{Sang-Eun Lee}
\author[1,$\ddagger$]{Jit Sarkar}
\author[4]{Kristin Kliemt}
\author[5]{Christian Schuessler-Langeheine}
\author[5]{Niko Pontius}
\author[4]{Cornelius Krellner}
\author[6,7]{Denis Vyalikh}
\author[1,2*]{Laurenz Rettig}

\affil[1]{Department of Physical Chemistry, Fritz Haber Institute of the Max Planck Society, Faradayweg 4-6, 14195, Berlin, Germany.}
\affil[2]{Department of Physics and Research Center OPTIMAS, RPTU University Kaiserslautern-Landau, Erwin-Schrödinger-Strasse, 67663, Kaiserslautern, Germany.}
\affil[3]{Institut für Physik und Astronomie, Technische Universität Berlin, Strasse des 17 Juni 135, 10623 Berlin, Germany.}
\affil[4]{Physikalisches Institut, Goethe-Universität Frankfurt, Max-von-Laue Stasse 1, 60438 Frankfurt am Main, Germany.}
\affil[5]{Helmholtz-Zentrum Berlin für Materialien und Energie, Albert-Einstein-Strasse 15, 12489, Berlin, Germany.}
\affil[6]{Donostia International Physics Center (DIPC), 20018 Donostia/San Sebastián, Basque Country, Spain.}
\affil[7]{IKERBASQUE, Basque Foundation for Science, 48013, Bilbao, Spain.}
\affil[$\dagger$]{Present address: Femtosecond Spectroscopy Unit, Okinawa Institute of Science and Technology Graduate University, 1919-1 Tancha, Onna-son, Kunigami-gun, 904-0495 Okinawa, Japan.}
\affil[$\ddagger$]{Present address: Paul-Drude-Institut für Festkörperelektronik, Leibniz-Institut im Forschungsverbund Berlin e.V., Hausvogteiplatz 5-7, 10117, Berlin, Germany.}
\affil[*]{Corresponding author. Email: arora@fhi-berlin.mpg.de, l.rettig@rptu.de}

\begin{document}
\date{}

\maketitle

\begin{small}
\begin{center}
\vspace{9pt}
\textbf{Abstract}    
\end{center}

\small \noindent 
Antiferromagnets (AFMs) promise fast, stable, and energy-efficient spintronic devices, but their lack of a net magnetic moment complicates spin manipulation and readout. New routes to control AFM spin arrangements, particularly on femtosecond timescales, are therefore essential for next-generation ultrafast spintronics. Optically induced modification of the magnetic free energy, specifically the magnetocrystalline anisotropy (MA), offers a powerful approach to achieve ultrafast AFM spin manipulation. Here, we demonstrate that a small in-plane magnetic field applied to a weakly anisotropic AFM, GdRh$_2$Si$_2$, significantly alters the ultrafast spin dynamics of the antiparallel Gd 4f moments while undergoing a metamagnetic transition. By employing ultrafast Resonant Magnetic X-Ray Diffraction, we observe a field-dependent increase of coherent magnon frequencies and a reversal in their oscillation amplitude. The findings are explained using the interplay of MA and Zeeman interaction. Our results demonstrate a novel way to optically control antiferromagnetic spin order by combining ultrafast optical excitation and magnetic fields.

\end{small}

\section*{Introduction}
Antiferromagnets (AFMs), due to their self-canceling spin arrangement, absence of stray fields and potential ultrafast spin dynamics in the terahertz regime, have recently gained enormous interest in the context of spintronic applications \cite{baltz_antiferromagnetic_2018}. Contrary to ferromagnets, which are the foundation of current magnetic information storage, the absence of net magnetization makes spin manipulation and detection in AFMs inherently more challenging. Therefore, new and efficient spin control methods that facilitate AFM-based spintronics devices are of great interest. To this end, a wide range of studies have come forward that utilize external means like electrical current \cite{wadley_electrical_2016,bodnar_writing_2018}, physical strain \cite{sapozhnik_manipulation_2017} and exchange bias \cite{park_spin-valve-like_2011, wang_room-temperature_2012} to achieve manipulation of antiferromagnetic order \cite{song_how_2018}. However, these approaches are limited in accessing the intrinsic ultrafast timescales of AFMs desirable for next generation spintronic devices. To overcome these constraints, non-equilibrium techniques utilizing ultrashort terahertz \cite{kampfrath_coherent_2011, zhang_generation_2023, zhang_spin_2024, schlauderer_temporal_2019, baierl_nonlinear_2016} and visible light pulses \cite{becker_ultrafast_2017,windsor_deterministic_2020,kimel_laser-induced_2004, kimel_inertia-driven_2009, kirilyuk_ultrafast_2010,stupakiewicz_ultrafast_2017,radu_transient_2011} have emerged as powerful tools, enabling spin manipulation in AFMs and ferrimagnets on sub-picosecond timescales.
\\
One approach to manipulate magnetic order in AFMs involves a modulation of the magnetic free energy. The Zeeman interaction arising from an external magnetic field provides an effective means to tailor this energy landscape. While considered largely robust against magnetic fields, AFMs do exhibit spin response via the so-called metamagnetic transitions. In simple cases, a large magnetic field comparable to the exchange interaction induces a first-order metamagnetic transition, abruptly flipping the antiferromagnetically coupled moments into a paramagnetic state (spin flip). Additionally, in AFMs with magnetic anisotropy much smaller compared to the intersublattice exchange interaction, a small magnetic field leads to the spin-flop (SF) transition where the sublattice magnetizations orient perpendicular to the magnetic field \cite{stryjewski_metamagnetism_1977}. Such a metamagnetic transition substantially lowers the magnetic field required for manipulating weakly anisotropic AFMs, making experimental control far more feasible.
\\
In addition to the Zeeman interaction, manipulating the magnetic ions' local anisotropy using an optical excitation has proven to be a promising method for ultrafast control of antiferromagnetic order \cite{windsor_deterministic_2020, kimel_laser-induced_2004, schlauderer_temporal_2019, baierl_nonlinear_2016}. Laser-induced displacement of the magnetic anisotropy can alter the spin orientation on ultrafast timescales, in response to a shift of the magnetic easy-axis. Combining such a transient manipulation of the magnetic anisotropy with Zeeman energy from an external magnetic field can enrich the free energy landscape, facilitating multi-modal AFM spin manipulation using these two mechanisms as control parameters.
\\
In this work, we investigate the ultrafast dynamics of the collinear AFM GdRh$_2$Si$_2$ under the influence of a magnetic field using Time resolved-Resonant X-ray Diffraction (tr-RXD). In comparison to magneto-optical methods and linear dichroism, tr-RXD provides a direct determination of the transient spin structure via the diffraction structure factor \cite{fink_resonant_2013,hill_x-ray_1996}. GdRh$_2$Si$_2$ is a magnetically soft easy-plane antiferromagnet with a weak coupling between the half-filled Gd 4f shells (l=0) and the crystal field. Additionally, it exhibits a very small temperature-dependent anisotropy within the easy-plane with an SF field of 0.1 T \cite{kliemt_single_2015, kliemt_gdrh_2017, slade_temperature-dependent_2025}. When optically excited, the system exhibits coherent magnon oscillations through ultrafast manipulation of the in-plane anisotropy \cite{windsor_deterministic_2020}. Interestingly, under an external magnetic field, we observe a field-dependent increase in frequency of the optically excited coherent oscillations. Moreover, as the system undergoes a spin-flop, the amplitude of oscillations decreases, and flips its sign at larger magnetic fields. We explain these findings within a model based on the magnetic anisotropy and the Zeeman interaction with an antiferromagnetic exchange as competing mechanisms. The modeled spin dynamics account for both the increase in oscillation frequency and the amplitude sign reversal, as a consequence of the field-dependent curvature and temporal shift of the transient magnetic free energy surface.

\section*{Results}
\subsection*{Equilibrium behavior: Magnetic field-induced spin-flop} 
\begin{figure}
    \centering
    \includegraphics[width=1\linewidth]{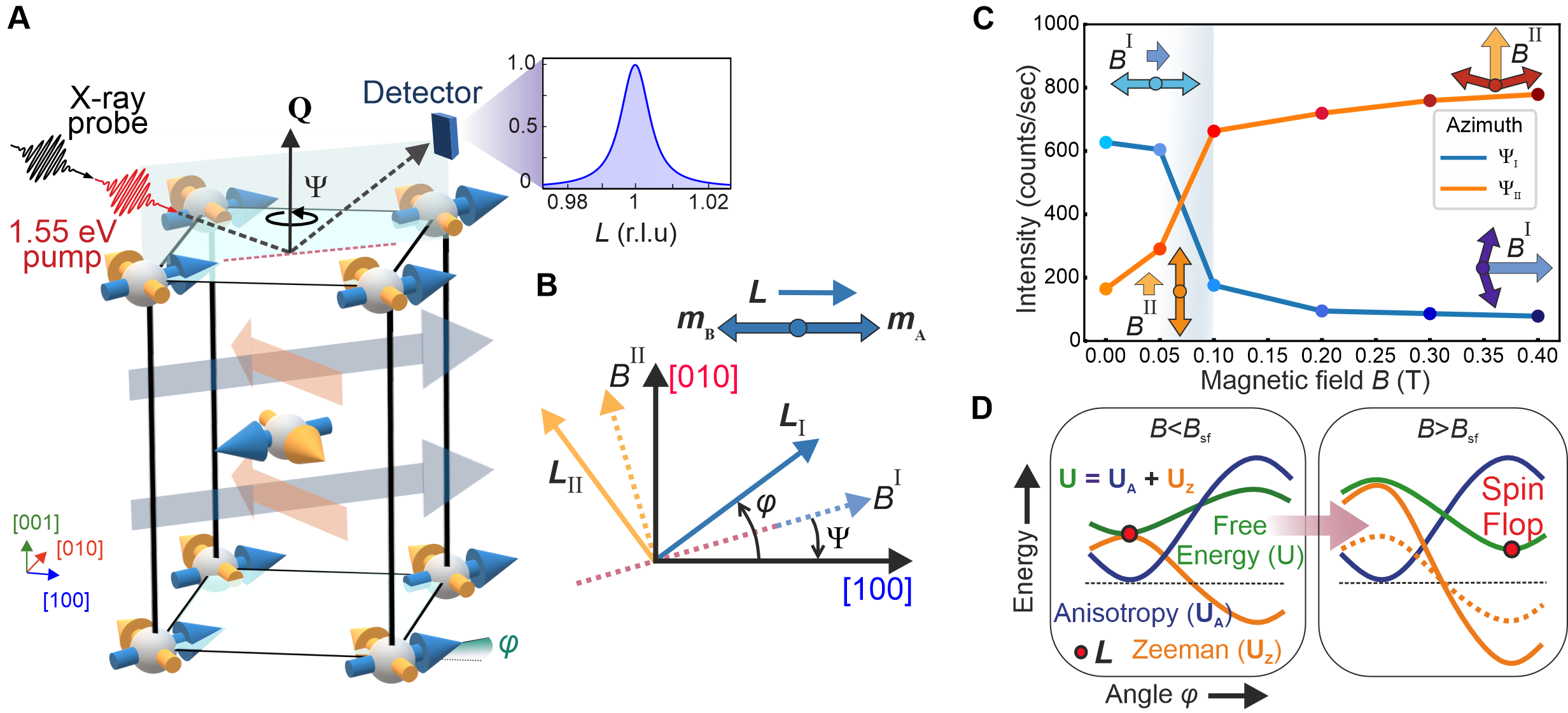}
    \caption{\textbf{Magnetic field dependence of the AFM order in equilibrium.} \textbf{(A)} Schematic description of the experimental geometry for tr-RXD in GdRh$_2$Si$_2$. Only the Gd ions along with the localised 4f spins are shown. The blue and orange solid arrows represent the Gd spins in two azimuthal orientations $\Psi_{\mathrm{I}}$ and $\Psi_{\mathrm{II}}$, respectively. The corresponding magnetic field directions are described by the transparent arrows. The blue rectangle represents the scattering plane. \textbf{(B)} In-plane alignment of the AFM order parameters (solid arrows) and applied magnetic fields (dotted arrows) for the two magnetic domains. The pink dotted line represents the in-plane orientation of the scattering plane, also seen in \textbf{(A)}. \textbf{(C)} Magnetic field dependent diffraction intensity for $\Psi_{\mathrm{I}}$ and $\Psi_{\mathrm{II}}$. The data is normalized to the input X-ray flux (see Supplementary Discussion 1). Blue and orange arrows describe the respective spin orientations, which undergo a SF transition (shaded region). \textbf{(D)} Magnetic anisotropy (blue) and Zeeman energy (orange), contributing to the total Free energy (green), for fields below (left) and above (right) the SF transition field \textit{B}$_\mathrm{sf}$.}
    \label{fig:Fig1}
\end{figure}

To characterize the equilibrium magnetic field dependence of the antiferromagnetic order in GdRh$_2$Si$_2$, the magnetic (001) reflection was probed at the Gd M$_5$ edge. This magnetic peak provides sensitivity exclusively to the long-range antiferromagnetic order$-$specifically, to the staggered magnetization $\bm{L}=\bm{m}_{\mathrm{A}}-\bm{m}_{\mathrm{B}}$, where $\bm{m}_{\mathrm{A}}$ and $\bm{m}_{\mathrm{B}}$ denote the Gd 4f moments of the two ferromagnetic sublattices. Since the scatterers are not isotropic but ordered spins confined to the ab plane, the diffraction intensity acquires a dependence on the azimuthal angle $\Psi$ (Fig. \ref{fig:Fig1}A). $\Psi$ represents the angle of the [100] axis with respect to the scattering plane, defined by the incident and scattered X-rays (blue rectangle, Fig \ref{fig:Fig1}A). Probing the scattered intensity by rotating the sample around $\Psi$ allows us to determine the orientation of $\bm{L}$ within the ab plane. For the (0 0 1) magnetic peak, the diffraction intensity is described by the following equation \cite{hill_x-ray_1996}, 
\begin{equation}
    \hspace{0.10\textwidth}I(\Psi, B) \propto |\bm{L}\cos\left(\Psi+\varphi(B)\right)|^2 \hspace{0.5cm}
    \label{eq:eq1}
\end{equation}
Here, \textit{B} is the applied in-plane magnetic field and $\varphi$(\textit{B}) is the magnetic field-dependent orientation of $\bm{L}$ relative to the [100] direction. In the absence of \textit{B}, $\varphi$ is the magnetic easy-axis oriented close to [110] axis at low temperatures. In order to determine $\varphi$(\textit{B}), measuring $I(\Psi,B)$ for at least two values of $\Psi$ is required. Therefore, two sets of measurements were performed on azimuths $\Psi_{\mathrm{I}}$ and $\Psi_{\mathrm{II}}$, rotated by 90$^\circ$ with respect to each other. The two azimuthal orientations were realized by measuring two uniform 90$^\circ$ separated magnetic domains which exist as a consequence of a four-fold symmetry in the tetragonal lattice \cite{kliemt_gdrh_2017}. An external magnetic field \textit{B} (depicted by transparent shaded arrows in Fig. \ref{fig:Fig1}A) was applied nearly parallel to the spins at each azimuth to induce a spin-flop transition. 
According to equation (\ref{eq:eq1}), the intensity $I(\Psi,B)$ is maximal when the spins are aligned within the scattering plane ($\Psi+\varphi \approx 0$ when $\bm{L}$ $\parallel$ scattering plane, pink line in Fig. \ref{fig:Fig1}B). A change in $I(\Psi,B)$ can occur by manipulating $\varphi$, by rotating $\Psi$ or by demagnetizing the probed region, which reduces $|\bm{L}|$ \cite{windsor_deterministic_2020}.
\\
Measurements of the Bragg peak intensity as a function of magnetic field strength \textit{B} at $\Psi_{\mathrm{I}}$ (blue) and 90-degree rotated $\Psi_{\mathrm{II}}$ (orange), are presented in Fig. \ref{fig:Fig1}C. Below 0.1 T, the intensity at $\Psi_{\mathrm{I}}$ is much higher compared to that at $\Psi_{\mathrm{II}}$, indicating a spin alignment almost parallel (perpendicular) to the scattering plane at $\Psi_{\mathrm{I}}$ ($\Psi_{\mathrm{II}}$). As \textit{B} increases, the intensity at $\Psi_{\mathrm{II}}$ increases drastically around 0.1 T, reaching saturation at higher magnetic fields, while the intensity at $\Psi_{\mathrm{I}}$ exhibits the opposite behavior. Since the sample is fixed (constant $\Psi$) when a field is applied, intensity variations must occur due to changes in $\varphi$ or $|\bm{L}|$ (equation (\ref{eq:eq1})). At fields much smaller than the exchange field, $|\bm{L}|$ is not expected to vary which leaves only $\varphi$ \cite{kliemt_gdrh_2017}. Therefore, the observed changes in the intensity after \textit{B}=0.05 T suggest an in-plane rotation of the antiferromagnetically ordered spins away from the direction of applied magnetic field, indicating a spin-flop transition where the spins at each azimuth approach a perpendicular orientation to the applied magnetic field above \textit{B}$=$0.1 T, as illustrated schematically in Fig. \ref{fig:Fig1}C. \\
An insight into the mechanism of the observed spin-flop transition can be gained through a phenomenological free energy model, which has been employed previously to explain various processes in ultrafast magnetism \cite{baierl_nonlinear_2016, schlauderer_temporal_2019, zhang_spin_2024}. We define the net free energy density of the Gd 4f spin system in equation (\ref{eq:eq2a}) as a combination of magneto-crystalline anisotropy ($U_\mathrm{A}$) and an effective Zeeman energy ($U_\mathrm{Z}$) that combines the antiferromagnetic exchange and the magnetic field interaction.
Equation (\ref{eq:eq2b}) defines $U_\mathrm{A}$ as a uniaxial basal anisotropy, indicated by our single-domain data in comparison to a biaxial basal anisotropy reported for mixed-domain measurements \cite{kliemt_gdrh_2017, ehlers_uniaxial_2020}. Here, \textit{K} is the anisotropy constant, $\varphi_{0}$ is the magnetic easy-axis orientation, and $\varphi$ is the in-plane spin orientation. Equation (\ref{eq:eq2c}) represents the effective Zeeman energy ($U_\mathrm{A}$), which depends on the angle between the spins and the magnetic field, expressed as $\varphi+\Psi$ (see Fig. \ref{fig:Fig1}B). The scaling factor \textit{B}$_{0}$ governs the stiffness of the AFM spin order against an external magnetic field which effectively depends on the AFM order parameter and the antiferromagnetic exchange constant. Note the $\pi$-periodicity of $U_\mathrm{Z}$ in contrast to the $2\pi$-periodicity characteristic of ferromagnetic exchange. The total magnetic free energy \textit{U}, comprising contributions from $U_\mathrm{A}$ and $U_\mathrm{Z}$, determines the effective field-dependent in-plane spin orientation \cite{kliemt_gdrh_2017,slade_temperature-dependent_2025}. For our purposes, equation (\ref{eq:eq2a}) is intended to describe the influence of relatively small applied fields on the rotation of $\bm{L}$, and does not account for the spin-flip transition that occurs at fields approaching the strength of the antiferromagnetic exchange interaction.
\begin{subequations}
\begin{equation}
    U(\varphi) = U_\mathrm{A}(\varphi) + U_\mathrm{Z}(\varphi)
    \label{eq:eq2a}
\end{equation}
\begin{equation}
    U_\mathrm{A}(\varphi) = \frac{K}{2}\sin^2\left(\varphi - \varphi_0\right) 
    \label{eq:eq2b}
\end{equation}
\begin{equation}
    U_\mathrm{Z}(\varphi) = \frac{B}{2B_0}\cos2\left(\varphi + \Psi\right)
    \label{eq:eq2c}
\end{equation}
\end{subequations}
The interplay of the two terms in equation (\ref{eq:eq2a}) is schematically described in Fig. \ref{fig:Fig1}D. The orientation of the order parameter, $\bm{L}$, is determined by the configuration that minimizes the net free energy, \textit{U}. For a small \textit{B}, $\bm{L}$ is oriented close to the easy-axis which is determined by $U_\mathrm{A}$. As \textit{B} increases, the effective Zeeman term begins to dominate over $U_\mathrm{A}$, leading to a shift in the free energy minimum towards that of $U_\mathrm{Z}$. Since the field was applied such that ($U_\mathrm{Z}$)$_\mathrm{min}$ overlaps with the maximum of $U_\mathrm{A}$, the order parameter aligns perpendicular to the easy-axis, marking a spin-flop transition. 
\subsection*{Field-dependent ultrafast rotation dynamics}
\begin{figure}
    \centering
    \includegraphics[width=0.7\linewidth]{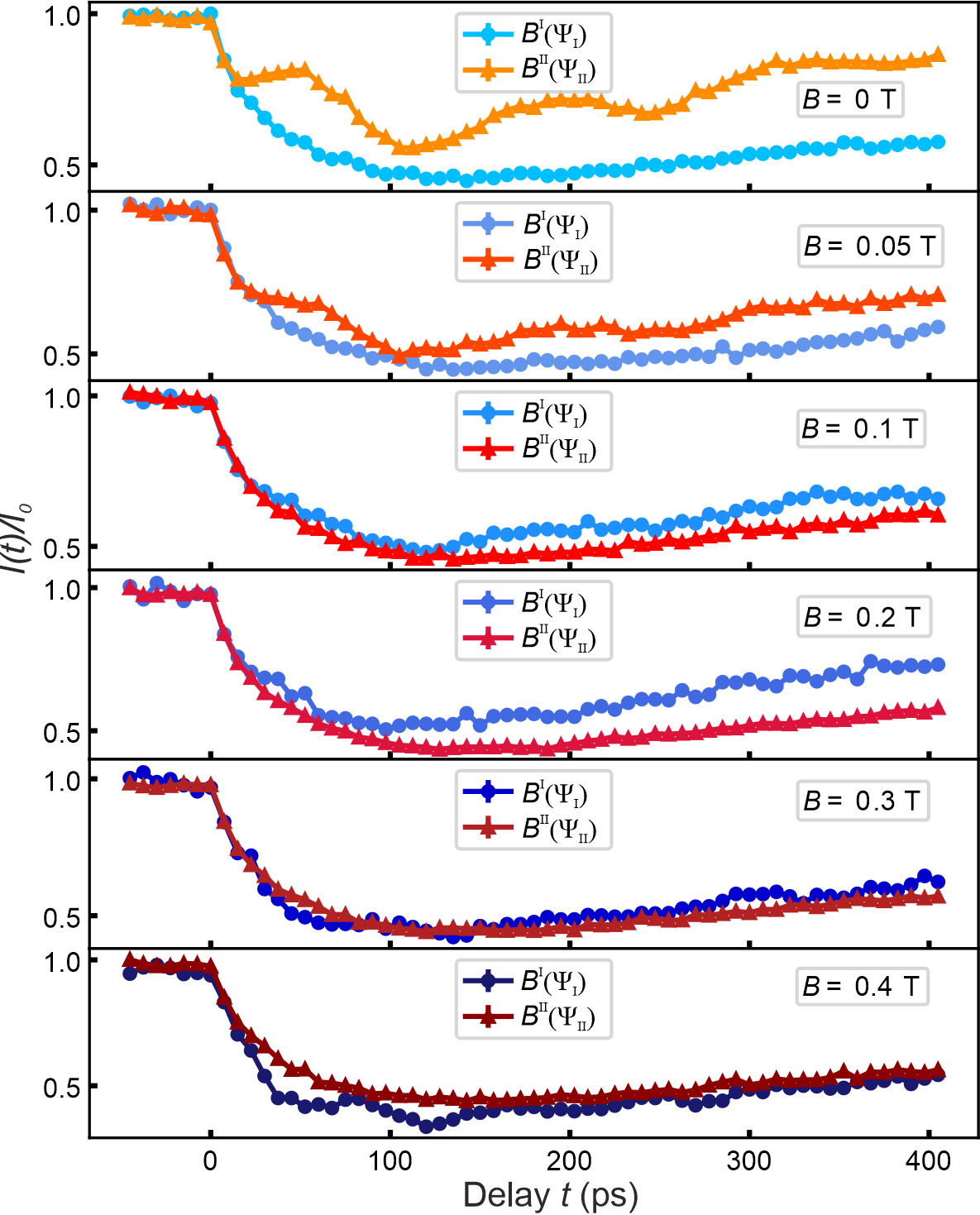}
    \caption{\textbf{Time-resolved intensity for the (001) Bragg reflection as a function of magnetic field strength.} For each applied field, the data is normalized to the mean of the unpumped diffraction signal (see methods). Each subplot contains data at the two azimuths $\Psi_\mathrm{I}$ and $\Psi_\mathrm{II}$ with magnetic field applied parallel to the corresponding field-free easy-axes to induce a spin-flop transition.}
    \label{fig:Fig2}
\end{figure}

\begin{figure}
    \centering
    \includegraphics[width=1\linewidth]{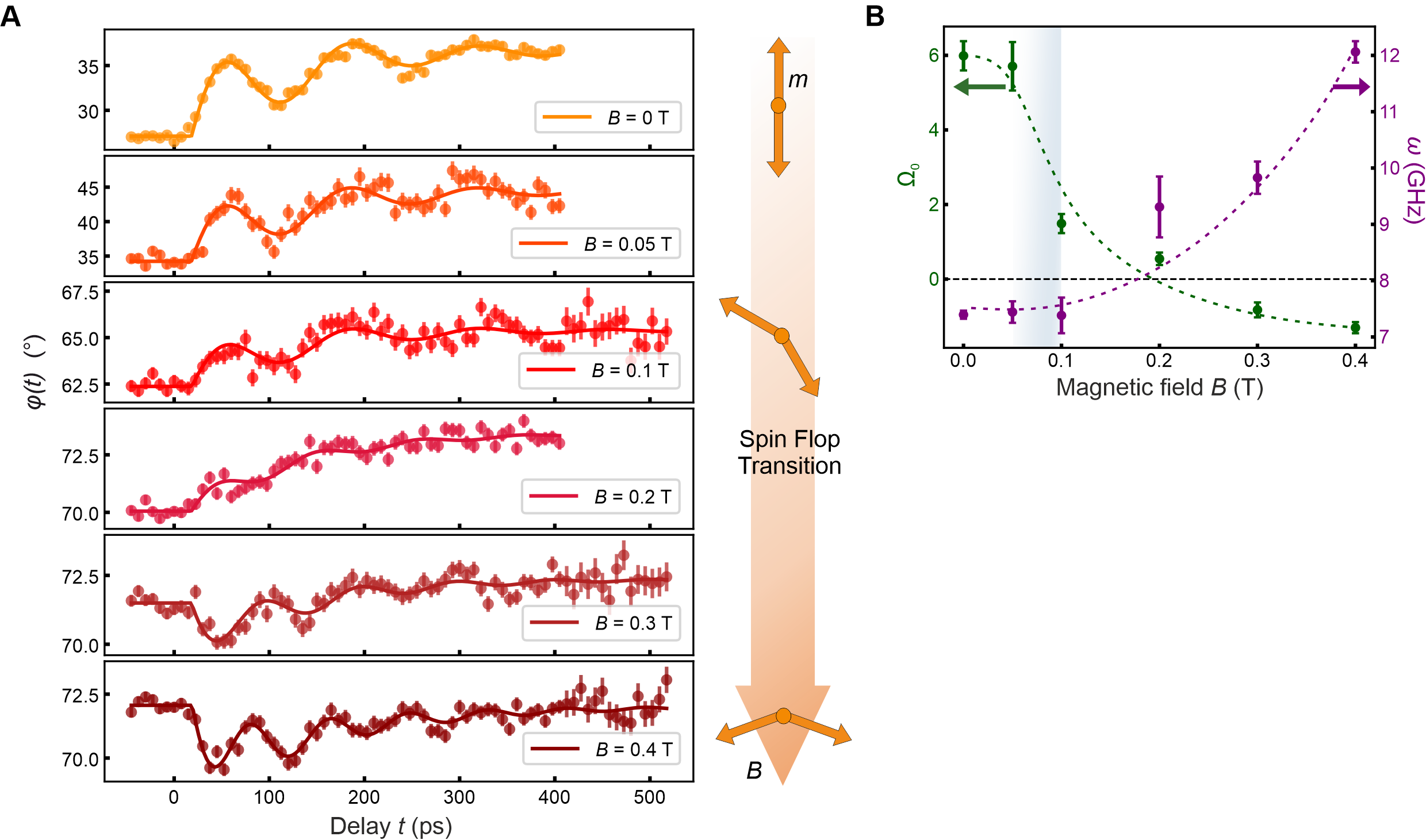}
    \caption{\textbf{Magnetic field-dependent $\varphi(t)$ dynamics.} \textbf{(A)} The extracted spin reorientation dynamics as a function of magnetic field strength \textit{B} fitted using equation (\ref{eq:eq3}). On the right is a schematic description of the sublattice orientation as the spin-flop transition occurs. \textbf{(B)} The fit parameters, amplitude (left) and the frequency of oscillations (right), as defined in equation (\ref{eq:eq4}), as a function of field strength. The dashed horizontal line marks the zero crossing of $\Omega_{0}$ to negative values signifying a reversal in spin orientation direction. The dashed curves are guide for the eye.}
    \label{fig:fig3}
\end{figure}

We now optically excite the system to transiently modify the magnetic anisotropy in the regime of the spin-flop transition. 1.55 eV pulsed laser with 2 mJ/cm$^2$ incident fluence excites the antiferromagnet and femtosecond X-ray pulses probe the magnetic order after a certain delay time, \textit{t}. 
Figure \ref{fig:Fig2} presents the transient diffraction intensity $I(t,\Psi)$ from the two azimuths, $\Psi_{\mathrm{I}}$ and $\Psi_{\mathrm{II}}$, under magnetic fields applied in the spin-flop geometry (parallel to the corresponding easy-axis). \\
For all magnetic fields, a long-lived reduction in $I(t,\Psi)$ is observed after $t_{0}$. Additionally, we find oscillations in $I(t,\Psi)$ for most applied field strengths. The oscillations are more pronounced in the $\Psi_{\mathrm{II}}$ data (shown in red, Fig. \ref{fig:Fig2}) for fields below the spin-flop transition (\textit{B}$<$0.1 T), and in $\Psi_{\mathrm{I}}$ data (blue) above it. This change is an effect arising due to the spin-flop. When $\bm{L}$ turns away from the scattering plane resulting in weaker signals, a change in $\varphi$ causes larger relative changes to $I(t,\Psi)$ in comparison to that at larger signals closer to the scattering plane (equation (\ref{eq:eq1})). Notably, as the field strength increases, the relative magnitude of $I(t,\Psi)$ between the two azimuths reverses: while at $\Psi_{\mathrm{I}}$ it is higher than $\Psi_{\mathrm{II}}$ at low fields, this ordering inverts at high fields. Additionally, the phase of the oscillations changes, becoming opposite at high fields (\textit{B}$=$0.4 T, $\Psi_{\mathrm{I}}$) compared to at low field (\textit{B}$=$0 T, $\Psi_{\mathrm{II}}$) (Fig. \ref{fig:Fig2}). \\
As with the equilibrium data, the time-resolved diffraction intensity is described by equation (\ref{eq:eq1}) where $\bm{L}$(\textit{t}) and $\varphi(t)$ represent the transient magnetization and spin orientation, respectively. Notably, the observed $\bm{L}(t)$ dynamics are independent of the applied magnetic field strength, implying that the field-dependent variations in $I(t,\Psi)$ arise solely from $\varphi(t)$ (see Supplementary Discussion 2). An understanding of the field-dependent rotation dynamics requires us to disentangle $\varphi(t)$ from $I(t,\Psi)$. To achieve this, we exploit the fact that the two azimuths are 90-degrees rotated in $\Psi$ while being under identical physical conditions of a spin-flop transition. Analyzing the ratio of $I(t,\Psi)$ at $\Psi_{\mathrm{I}}$ and $\Psi_{\mathrm{II}}$ effectively isolates $\varphi(t,B)$ by eliminating the contribution of $\bm{L}(t)$ (see Supplementary Discussion 3). The extracted rotation dynamics $\varphi(t,B)$ for various values of \textit{B} as a function of pump-probe delay \textit{t} are presented in Fig. \ref{fig:fig3}A. Two key features can be observed. First, at all magnetic fields, a gradual reorientation of the spin structure occurs after optical excitation, seen as a change in $\varphi(t)$ after \textit{t}$\sim$0 ps. The reorientation direction is towards higher angles at low fields and lower angles at higher fields. Notably, at \textit{B}$>$0.2 T, the spin orientation $\varphi(t)$ returns to its equilibrium spin orientation, $\varphi(0)$, much faster, and for \textit{B}$=$0.3 T, even overshoots $\varphi(0)$ to become positive after $\sim$150 ps. The second key aspect is the existence of damped oscillations superimposed on the slow reorientation of the spin structure.
The spin rotation dynamics $\varphi(t)$ are best described by equation (\ref{eq:eq3}).
\begin{equation}
    \varphi(t) = \varphi(0) + \Theta(t - t_0)\left(\Phi(t -t_0) + \Omega(t - t_0)\right)
\label{eq:eq3}
\end{equation}
Here, the fit function is defined as the sum of reorientation dynamics represented by $\Phi(t)$ and a damped oscillating term described by $\Omega(t)$. $\Theta(t - t_0)$ is the Heaviside step function. We emphasize here that for \textit{B}$>$0.2 T the observed $\varphi(t)$ dynamics cannot be described solely by a negative oscillation amplitude but also require an initial negative $\Phi(t)$. Accordingly, we define $\Phi(t)$ as the sum of a slow component, $\Phi_\mathrm{s}$, describing reorientation toward positive angles on a time scale $\tau_\mathrm{s}$, and a fast component, $\Phi_\mathrm{f}$, capturing reorientation toward negative angles (time scale $\tau_\mathrm{f}$) observed at high fields (see methods). The coherent oscillations $\Omega(t)$ are described by a damped sinusoidal function, defined in equation (\ref{eq:eq4}). Here, $\Omega_{0}$ and $\omega$ represent the oscillation amplitude and frequency, respectively.
\begin{equation}
\begin{gathered}
    \Omega(\mathrm{t})=\Omega_0 \sin (\omega t) e^{-t / \tau_{\text{damp}}}
\end{gathered}
\label{eq:eq4}
\end{equation}
Figure \ref{fig:fig3}B presents the field dependence of the frequency and amplitude of the coherent spin oscillations, the parameters most sensitive to the underlying dynamics. For small values of \textit{B} leading up to the spin-flop, $\omega$ remains relatively unchanged. At \textit{B}$=$0.2 T, the oscillations largely disappear, reflected in the increased uncertainty (Fig. \ref{fig:fig3}B). Beyond this field, $\omega$ increases sharply until $B = 0.4$ T. In contrast, $\Omega_{0}$ decreases following the spin-flop and becomes negative for \textit{B}$>$0.2 T, as marked by the dashed line in Fig. \ref{fig:fig3}B. The sign reversal in amplitude coincides with a change in the direction of spin reorientation $\Phi(t)$. Qualitatively similar $\varphi(t)$ behavior is observed at a lower incident pump fluence of 1 mJ/cm$^2$ (see Supplementary Discussion 4).

\subsection*{Free energy model}
\begin{figure}
    \centering
    \includegraphics[width=1\linewidth]{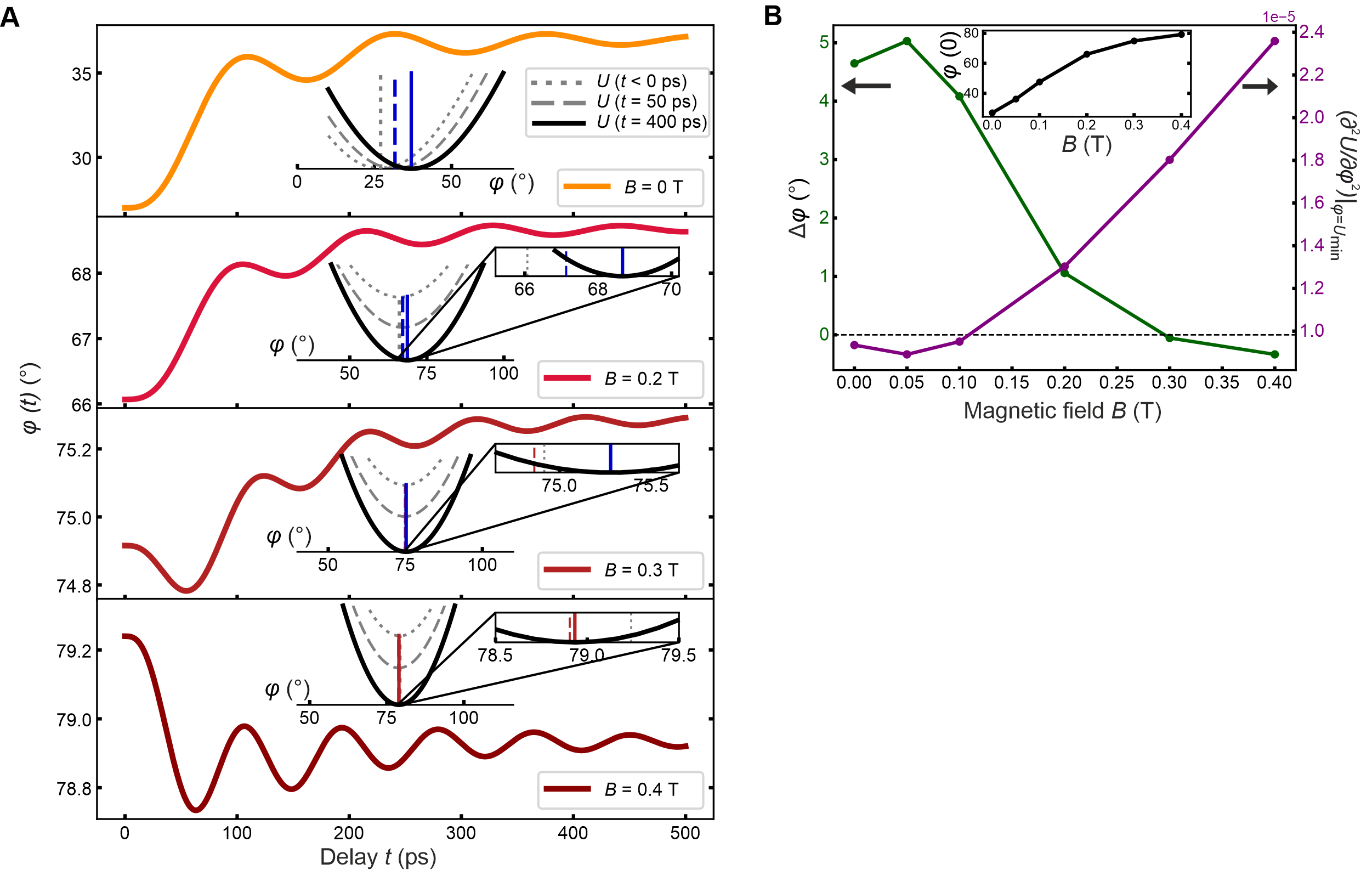}
    \caption{\textbf{Modeled field dependence of $\varphi(t)$ dynamics.} \textbf{(A)} Modeled spin reorientation dynamics under increasing magnetic field strength. The insets represent the calculated field-dependent free energy surfaces $U(\varphi,t$) at \textit{t}$=$0, 50 ps and 400 ps. The vertical lines correspond to the minima of the curves at the three delays. The zoomed section of the insets provides a closer insight into the direction of displacement in $U(\varphi$). \textbf{(B)} Magnetic field dependence of the calculated curvature of $U(\varphi$) at 400 ps on the right axis, and the displacement of $U(\varphi$) minimum in the first 50 ps on the left axis. The inset figure presents the calculated equilibrium $\varphi(0)$ values as a function of \textit{B} displaying the spin-flop transition.}
    \label{fig:Fig4}
\end{figure}

The experimental results reveal a systematic variation of the spin rotation dynamics under applied magnetic field. The effect of the spin-flop causing a sudden increase in $\omega$ and the sign reversal of $\Omega_{0}$ at higher fields warrants an understanding of the underlying mechanism. To this end, we construct a minimal free energy model that captures the essential features of the field-dependent ultrafast spin rotation dynamics. Upon optical excitation, the net magnetic free energy described in equation (\ref{eq:eq2a}) becomes time-dependent, defined in equation (\ref{eq:eq5a}). Here, the rest of the symbols have the same definitions as for the equilibrium case. The transient displacement of the easy-axis $\varphi_{0}(t)$ is defined in equation (\ref{eq:eq5b}) phenomenologically as an exponential function rising from its equilibrium value $\varphi_{0}(0)$ by a value $\eta_{0}$ with a time scale $\tau_{\varphi}$.
\begin{subequations}
    \begin{equation}
    U(\varphi,t) = \frac{K}{2}\sin^2\left(\varphi - \varphi_0(t)\right) + \frac{B}{2B_0}\cos2\left(\varphi + \Psi\right)
    \label{eq:eq5a}
    \end{equation}
    \begin{equation}
        \varphi_{0}(t) = \varphi_{0}(0)+\eta_{0}(1-e^{-t/\tau_{\varphi}})
    \label{eq:eq5b}
    \end{equation}
\end{subequations}
The spin reorientation dynamics resulting from the displacement of the easy-axis can be modeled by solving the classical equation of motion, defined in equation (\ref{eq:eq6}). 
\begin{equation}
    \Ddot{\varphi} + \gamma\Dot{\varphi} + \nabla U(\varphi,t) = 0   
    \label{eq:eq6}
\end{equation}
Here, $\gamma$ is a phenomenological damping constant and $\nabla U$ gives the torque acting on the Gd 4f spins generated by the abrupt shift of the easy-axis $\varphi_{0}(t)$. Equation (\ref{eq:eq6}) describes a second order differential equation that requires two initial conditions to solve numerically. The initial spin orientation $\varphi(0)$ is determined by the minimum of the equilibrium free energy, $\varphi(0)=U(t<0)_\mathrm{min}$, and the initial spin angular velocity is set to zero, $\Dot{\varphi}(0) = 0$. The resulting reorientation dynamics $\varphi(t)$ for different magnetic field strengths are presented in Fig. \ref{fig:Fig4}. The product $KB_\mathrm{0}$ is set to $0.303$ T yielding a spin-flop field and oscillation frequency consistent with experimental observations (Fig. \ref{fig:fig3}). Similarly, $\varphi_{0}(0) = 27^\circ$, $\Psi=0^\circ$, $\eta_0=10^\circ$, $\tau_{\varphi}=80$ ps and $\gamma=0.01$ ps$^{-1}$, are selected to closely reproduce the experimental data. The key features observed in the experimental data $-$ the increase in oscillation frequency, gradual reduction in oscillation amplitude as well as the reversal in reorientation direction after the spin-flop, are well captured in the modeled dynamics. \\ 
In order to understand the origin of the field dependence of the dynamical properties, we consider the time evolution of the transient free energy landscape $U(\varphi,t)$, plotted as insets to Fig. \ref{fig:Fig4}A, at equilibrium, \textit{t}$=$50 ps and \textit{t}$=$400 ps after the optical excitation. Analogous to a harmonic oscillator, the curvature around the free energy minima in our model corresponds to the frequency of coherent oscillations. Similarly, the displacement of $U(\varphi)_\mathrm{min}$ after optical excitation provides a measure of the amplitude of oscillations, while the initial direction of this shift determines its sign. To further explain the field dependence, we quantify these two properties: the curvature around the minimum at a later delay (\textit{t}$=$400 ps), defined as $\left.\partial^2U(\varphi)/\partial\varphi^2\right|_{\varphi=U_\mathrm{min}}$,
and the displacement of the minimum at an early delay (\textit{t}$=$50 ps), given by $\Delta\varphi=U(\varphi,t=50)_\mathrm{min}-U(\varphi,t=0)_\mathrm{min}$, presented in Fig. \ref{fig:Fig4}B.\\
The curvature around the free energy minimum increases progressively with the magnetic field strength, in correspondence with the observed increase in $\omega$. Furthermore, the equilibrium position of the free energy minimum $\varphi(0)$ shifts towards larger angles, marking the spin-flop transition (inset plot, Fig. \ref{fig:Fig4}B). On the other hand, the displacement $\Delta\varphi$ decreases with increasing \textit{B}, and becomes negative for \textit{B}$>$0.2 T. This behavior is further elucidated in the magnified view of the energy surfaces in Fig. \ref{fig:Fig4}A. Here, vertical lines mark the positions of the energy minima for different delays, showing their movement toward positive angles (blue) and/or negative angles (red). The reversal in spin reorientation observed for $B>0.2$ T arises when the initial displacement of the energy minimum, $U_{\text{min}}$, is directed toward negative angles, despite the positive displacement modeled in $\varphi_{0}(t)$ (described by $U_{A}$). Remarkably, depending on the value of \textit{B}, the spin orientation $\varphi(t)$ at later delays may either turn towards positive angles (\textit{B}$=$0.3 T) or remain below the equilibrium orientation $\varphi(0)$ (\textit{B}$=$0.4 T). The good agreement of the modeled $\varphi(t)$ dynamics with our observations demonstrates our ability to tailor the ultrafast spin dynamics using the magnetic free energy $U(\varphi,t)$, highlighting the strength of this simple yet powerful approach.

\subsection*{Discussion}
In conclusion, we studied the ultrafast magnetization dynamics of a magnetically soft collinear antiferromagnet as it undergoes a spin-flop transition. Time-resolved Resonant X-ray Diffraction allows us to gain sensitivity to the in-plane orientation of antiferromagnetically coupled 4f moments. The extracted spin orientation dynamics reveal a systematic variation in the frequency and amplitude of the optically induced coherent oscillations with an external magnetic field. A phenomenological magnetic free energy model based on the magnetic anisotropy potential and the Zeeman interaction explains the experimentally observed spin-flop transition, the field-dependent increase in oscillation frequency as well as the reversal in oscillation amplitude. \\
Our findings offer a novel way to manipulate the ultrafast spin dynamics of an antiferromagnet by influencing the magnetic free energy and provide key insights into the underlying mechanism. Thorough characterization of the dynamical free energy landscape demonstrated in this work might help identifying regimes where the switching of antiferromagnetic domains is feasible on ultrafast timescales, a prerequisite for antiferromagnetic spintronics. Moreover, while the dynamics in this work are tailored using static magnetic fields, employing also ultrafast magnetic field pulses such as generated by terahertz excitation \cite{zhang_spin_2024} could enable further control paradigms for antiferromagnets, with potential implications for future spintronic devices.

\section*{Materials and Methods}
\subsection*{Sample Preparation}
GdRh$_2$Si$_2$ single crystalline samples studied in the experiments were grown using the modified Bridgman method as described in ref \cite{kliemt_single_2015}. The crystals used (size $\sim$ 1 mm$^{3}$) were much larger compared to the beam spot sizes. Due to the layered crystal structure, the sample normal was aligned parallel to the tetragonal [001] direction. 
\subsection*{Time-resolved RXD experiment}
Time-resolved Resonant X-ray Diffraction experiments were carried out in scattering geometry in an ultrahigh vacuum (UHV) chamber using 100-fs X-ray pulses from the Femtoslicing facility at BESSY II electron storage ring operated by the Helmholtz-Zentrum Berlin für Materialien und Energie \cite{holldack_femtospex:_2014}. A superconducting vector magnet installed inside the UHV chamber allowed the application of magnetic fields up to 0.7 T at arbitrary angles in the sample plane while staying in the diffraction geometry. \\
RXD measurements were performed for the Gd (0 0 1) magnetic peak by tuning X-rays near the Gd M$_5$ edge ($\sim$1190 eV). $\sigma$-polarized incoming photons ensured that only $\sigma$-$\pi'$ scattering channel contributed to the magnetic signal, as the $\sigma$–$\sigma'$ channel is forbidden. \\
For the time-resolved experiment, a 3 KHz repetition rate pump laser (800 nm) was used to excite the sample and X-ray pulses with 6 KHz repetition rate were used to probe the dynamics such that after every pump pulse, a pumped and an unpumped signal are acquired. The unpumped signal (averaged over all pump-probe delays) provides the equilibrium magnetic field dependence of the magnetic peak (Fig. \ref{fig:Fig1}C) and also acts as a normalization signal for the pumped channel (Fig. \ref{fig:Fig2}). The pump and probe beam spot profiles were set to approximately (390$\times$480) $\mathrm{\mu}\textit{m}^2$ and (170$\times$170) $ \mu\textit{m}^2$, respectively. All measurements were performed at 20 K, much below the Néel temperature, T$_\mathrm{N}$=107 K. 
\\
The detection scheme enabled single-photon counting, allowing the measured intensity to be interpreted as photon counts per second, with corresponding uncertainties given by $\sqrt{I}$. Error bars in Figs. \ref{fig:Fig1}–\ref{fig:fig3} follow standard error propagation.
\\
The reorientation dynamics curves in Fig. \ref{fig:fig3}A were fit to a sum of a fast and slow exponential (equation (\ref{eq:meth_eq1})).
\begin{equation}
\begin{gathered}
    \Phi(t)=\Phi_\mathrm{s}\left(1-e^{-t / \tau_\mathrm{s}}\right) - \Phi_\mathrm{f}\left(1-e^{-t / \tau_\mathrm{f}}\right)\\
\end{gathered}
\label{eq:meth_eq1}
\end{equation}
$\Phi_\mathrm{f}$ is fixed to zero for \textit{B}$<$0.3 T since a reversal in reorientation direction is observed only for higher field strengths.

\bibliographystyle{unsrt}
\bibliography{references_abr_journals}

\section*{Acknowledgments}
Time-resolved soft X-ray diffraction measurements were carried out at the UE56/1 beamline at the BESSY II electron storage ring operated by the Helmholtz-Zentrum Berlin für Materialien und Energie \cite{holldack_femtospex:_2014}. The static measurents for sample characterization were carried out at the PM3 beamline at the same facility. We would like to thank Dr. Torsten Kachel for assistance during the experiment. This work was funded by the Deutsche Forschungsgemeinschaft (DFG, German Research Foundation) within the Emmy Noether programme under Grant No. RE 3977/1-2, within the SFB/TRR 227 “Ultrafast Spin Dynamics” (projects B07, project-ID: 328545488), the research unit FOR5750 "OPTIMAL" (Project B03, project-ID: 531215165) and within Grant No. KR3831/5-1. 

\clearpage

\appendix
\newcounter{suppdiscussion}

\newcommand{\suppdiscussion}[1]{%
  \refstepcounter{suppdiscussion}%
  \section*{Supplementary Discussion \thesuppdiscussion\hspace{1em}#1}%
  \addcontentsline{toc}{section}{Supplementary Discussion \thesuppdiscussion: #1}%
}

\titleformat{\section}[hang]{\normalfont\Large\bfseries}{\thesection}{1em}{}

\setcounter{equation}{0}
\setcounter{figure}{0}

\renewcommand{\theequation}{S\arabic{equation}}
\renewcommand{\thefigure}{S\arabic{figure}}

\renewcommand{\theHequation}{supp.\arabic{equation}}
\renewcommand{\theHfigure}{supp.\arabic{figure}}

\begin{center}

    {\LARGE\bfseries Supplementary Information\par}

    \vspace{1cm}

    {\Large\bfseries
    Magnetic Field-Dependent Ultrafast Control
    of an Antiferromagnet\par}

    \vspace{1cm}

    {\large
    Abeer Arora$^{1,2^*}$,
    Yoav Will Windsor$^{3}$,
    Sang-Eun Lee$^{1,\dagger}$,
    Jit Sarkar$^{1,\ddagger}$,
    Kristin Kliemt$^{4}$,
    Christian Schuessler-Langeheine$^{5}$,
    Niko Pontius$^{5}$,
    Cornelius Krellner$^{4}$,
    Denis V. Vyalikh$^{6,7}$,
    Laurenz Rettig$^{1,2^*}$\par}

    \vspace{0.5cm}

    {\small
    $^{1}$Department of Physical Chemistry, Fritz Haber Institute of the Max Planck Society, Faradayweg 4-6, 14195, Berlin, Germany.\\
    $^{2}$Department of Physics and Research Center OPTIMAS, RPTU University Kaiserslautern-Landau, Erwin-Schrödinger-Strasse, 67663, Kaiserslautern, Germany.\\
    $^{3}$Institut für Physik und Astronomie, Technische Universität Berlin, Strasse des 17 Juni 135, 10623 Berlin, Germany.\\
    $^{4}$Physikalisches Institut, Goethe-Universität Frankfurt, Max-von-Laue Stasse 1, 60438 Frankfurt am Main, Germany.\\
    $^{5}$Helmholtz-Zentrum Berlin für Materialien und Energie, Albert-Einstein-Strasse 15, 12489, Berlin, Germany.\\
    $^{6}$Donostia International Physics Center (DIPC), 20018 Donostia/San Sebastián, Basque Country, Spain.\\
    $^{7}$IKERBASQUE, Basque Foundation for Science, 48013, Bilbao, Spain.\\
    $^{\dagger}$Present address: Femtosecond Spectroscopy Unit, Okinawa Institute of Science and Technology Graduate University, 1919-1 Tancha, Onna-son, Kunigami-gun, 904-0495 Okinawa, Japan.\\
    $^{\ddagger}$Present address: Paul-Drude-Institut für Festkörperelektronik, Leibniz-Institut im Forschungsverbund Berlin e.V., Hausvogteiplatz 5-7, 10117, Berlin, Germany.\\
    $^*$Email: arora@fhi-berlin.mpg.de, l.rettig@rptu.de\par}

\end{center}

\vspace{1cm}

\begin{figure}
    \centering
    \includegraphics[width=\linewidth]{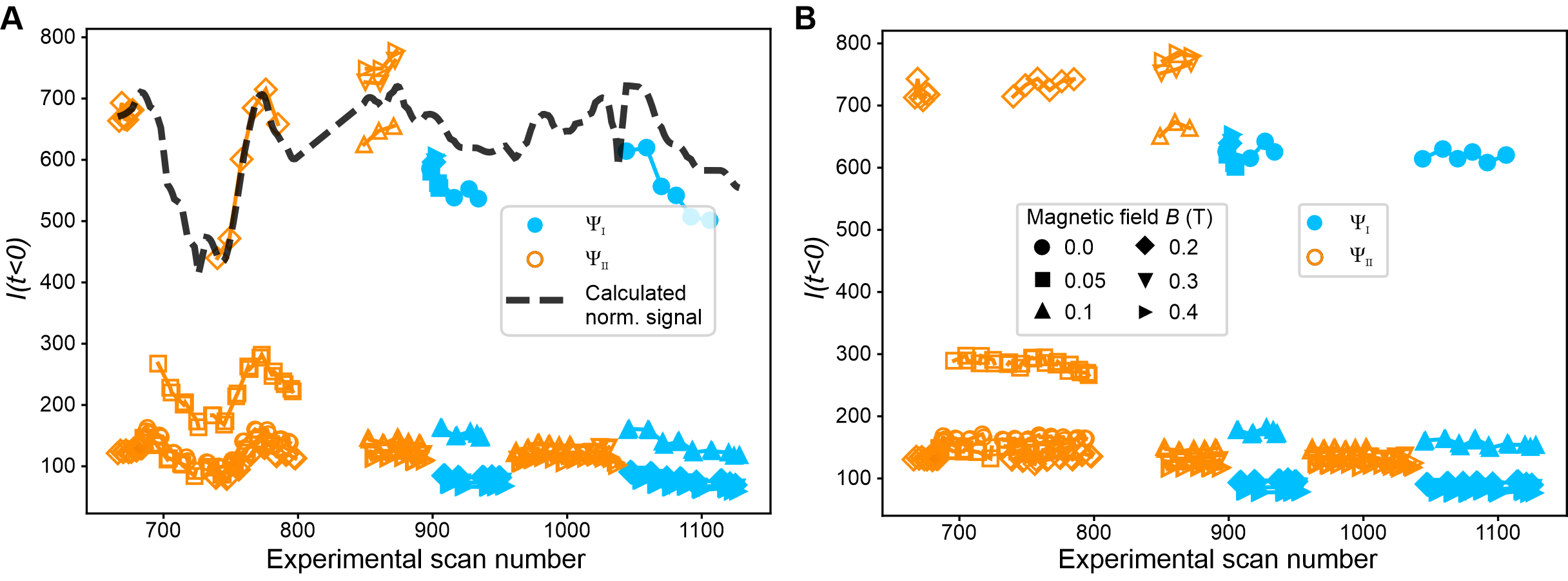}
    \caption{\textbf{X-ray flux normalization.} \textbf{(A)} Equilibrium diffraction intensity $I(t<0)$ for different scan numbers corresponding to delay-dependent measurements at $\Psi_{\mathrm{I}}$ (blue) and $\Psi_{\mathrm{II}}$ (orange) for various magnetic field parameters. The black dashed line is the approximated normalization signal representing the background X-ray flux. \textbf{(B)} $I(t<0)$ for all scans after normalizing the background variation obtained in \textbf{(A)}.}
    \label{fig:fig1}
\end{figure}

\clearpage
\suppdiscussion{X-Ray flux normalization}
The Time resolved-Resonant X-ray Diffraction (tr-RXD) measurements were conducted at a synchrotron slicing source, where small drifts in the incident X-ray flux, e.g. due to variations in the spatial overlap of the slicing beam with the electron bunch [27], can occur over extended acquisition times. For a quantitative analysis, such drifts need to be corrected. Figure \ref{fig:fig1}A shows the unpumped diffraction intensity of the (001) magnetic Bragg peak at negative pump–probe delays, $I(t<$0), for all delay scans at $\Psi_{\mathrm{I}}$ and $\Psi_{\mathrm{II}}$, represented by unique scan numbers. The data span over 2.5 days, with repeated scans (each dataset in the figure) under identical magnetic field parameters to improve statistics. The observed difference in the intensity between different datasets arises due to the effect of magnetic field on equilibrium spin orientation $\varphi$ (equation (1), main text). However, intensity variations within each dataset with identical conditions, particularly in scans up to $\sim$800, arises due to the incident X-ray flux drifts. These intensity fluctuations complicate statistical averaging and distort the relative intensities between $\Psi_{\mathrm{I}}$ and $\Psi_{\mathrm{II}}$ required in equation (\ref{eq:SI-eq4}) discussed later in supplementary discussion 3. To correct for these slow drifts of the incident X-ray intensity, we apply a normalization procedure: all datasets were scaled to a reference dataset ($B=0.2$ T applied to $\Psi_{\mathrm{II}}$ in spin-flop geometry, Fig. \ref{fig:fig1}), the resulting signal was smoothed to approximate the variation in X-ray intensity (black dashed line, Fig. \ref{fig:fig1}A), and each scan was normalized to this signal (Fig. \ref{fig:fig1}B).\\
This procedure effectively corrects for intensity variations, enabling reliable extraction of the equilibrium spin orientation values presented in Fig. 3 of the main text. While correction of these long-term variations proved to be important for proper data analysis, intensity variations of $I(t)$ within the time span of individual delay scans, investigated by the delay-dependent umpumped signal (see methods), were negligible due to the slow time scales of the drifts compared to the acquisition time of individual scans.

\begin{figure}
    \centering
    \includegraphics[width=\linewidth]{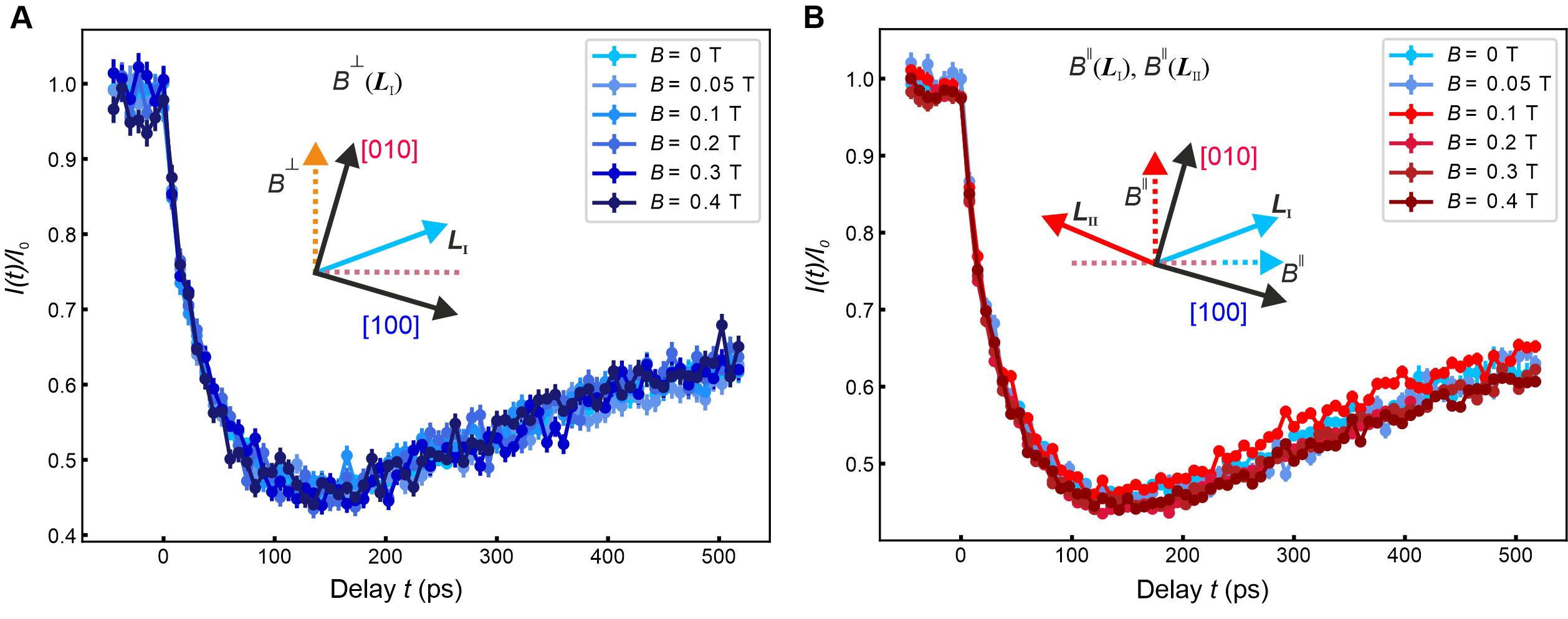}
    \caption{\textbf{Effect of magnetic field on $\bm{L}(t)$ dynamics.} \textbf{(A)} Normalized diffraction intensity $I(t)$/$I_0$ as a function of pump-probe delay measured at $\Psi_{\mathrm{I}}$ for different magnetic fields applied perpendicular to the scattering plane, as shown schematically. \textbf{(B)} Normalized $I(t)$ measured in the parallel field spin-flop (SF) geometry. Before the SF transition (\textit{B}$<$0.1 T), the data at $\Psi_{\mathrm{I}}$ (parallel fields applied to $\bm{L}_{\mathrm{I}}$) is shown, and after the SF transition, $\Psi_{\mathrm{II}}$ data is shown (parallel fields applied to $\bm{L}_{\mathrm{II}}$).}
    \label{fig:fig2}
\end{figure}

\begin{figure}
    \centering
    \includegraphics[width=1\linewidth]{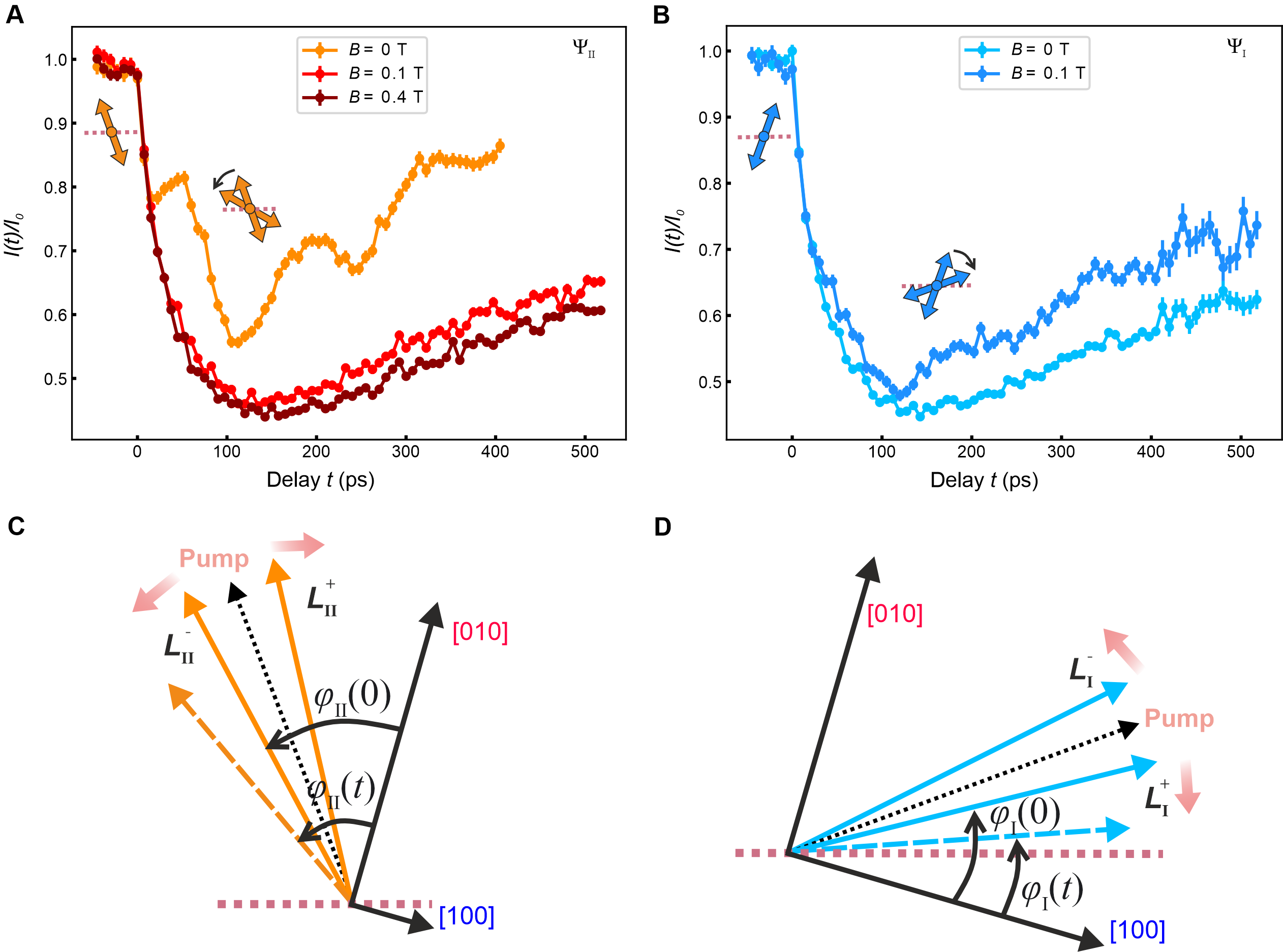}
    \caption{\textbf{Identification of magnetic subdomains from $I(t)$ dynamics.} Normalized diffraction intensity $I(t)$/$I_0$ as a function of pump-probe delay in the SF geometry at $\Psi_{\mathrm{II}}$ \textbf{(A)} and $\Psi_{\mathrm{I}}$ \textbf{(B)} for selected field strengths. The schematically described sublattice moments show the direction of AFM spin reorientation after the optical excitation with respect to the scattering plane (pink dotted line). Angle definitions of the staggered magnetization subdomains $\bm{L}_{\mathrm{II}}^\pm$ \textbf{(C)} and $\bm{L}_{\mathrm{I}}^\pm$ \textbf{(D)} before and after the optical excitation. Black dotted line represents the equilibrium easy-axis.}
    \label{fig:SI-fig3}
\end{figure}

\suppdiscussion{Effect of magnetic field on staggered magnetization dynamics}
The diffraction intensity expression in equation (1) of the main text contains two dynamical variables, $\bm{L}(t)$ and $\varphi(t)$. While the main text predominantly discusses the field-dependent reorientation dynamics of the antiferromagnetic spin order $\varphi(t)$, here, we also briefly discuss the dynamics of $\bm{L}(t)$. In order to investigate the effect of magnetic fields on the magnetization dynamics, isolating $\bm{L}(t)$ dynamics from the coherent oscillations is required. Due to equation (1) in the main text, this is achieved experimentally for the cases when the spin order aligns close to the scattering plane ($\Psi+\varphi\sim0$). In such a scenario, $I(t)$ is relatively insensitive to the small changes in $\varphi(t)$ and can be regarded as a measure of $\bm{L}(t)$ alone. We discuss two geometries in which such a spin orientation arises. First, magnetic field applied perpendicular to the scattering plane at $\Psi_{\mathrm{I}}$ pins $\bm{L}_{\mathrm{I}}$ to the scattering plane (Fig. \ref{fig:fig2}A). The second case is that of the spin-flop transition discussed in the main text (magnetic field applied parallel to $\bm{L}$ where, $\bm{L}_{\mathrm{I}}$ in $\Psi_{\mathrm{I}}$ is close to the scattering plane before the SF transition, and after the transition, $\bm{L}_{\mathrm{II}}$ in $\Psi_{\mathrm{II}}$ approaches the scattering plane (Fig. \ref{fig:fig2}B)). In both geometries, the similarity of the data reveals that the influence of the applied magnetic field on the dynamics of the magnitude of $\bm{L}$ is below our sensitivity. Thus, we assume a common, magnetic-field independent dynamics $\bm{L}(t)$ in the following sections.
\suppdiscussion{Derivation of reorientation dynamics \texorpdfstring{$\varphi(t,B)$}{phi(t,B)}}
The four-fold symmetry of the GdRh$_2$Si$_2$ tetragonal lattice allows the formation of two 90$^\circ$-rotated antiferromagnetic domains [24, 25]. Consequently, measuring the diffraction intensity at these two domains, as done in this experiment, is equivalent to probing two sample azimuths rotated by 90$^\circ$. For each domain, a uniform region was identified, labeled $\Psi_{\mathrm{I}}$ and $\Psi_{\mathrm{II}}$ in the main text, where tr-RXD measurements were conducted. \\
In Figs. \ref{fig:SI-fig3}A and \ref{fig:SI-fig3}B, we re-plot the normalized diffraction intensity data under SF geometry from Fig. 2 of the main text at selected magnetic fields for $\Psi_{\mathrm{II}}$ and $\Psi_{\mathrm{I}}$, respectively.
Equation (\ref{eq:SI-eq1}) defines the expression for $I(t)$ at $\Psi_{\mathrm{I}}$ (see equation (1) of the main text). The corresponding expression for $\Psi_{\mathrm{II}}$, defined in equation (\ref{eq:SI-eq2}), is 90$^\circ$ phase shifted due to the effective rotation of its azimuth ($\Psi_\mathrm{II} = 90^\circ + \Psi_\mathrm{I}$). 
\begin{equation}
    I_{\mathrm{I}}(B, t) \propto \left|\bm{L}_{\mathrm{I}}(t) \cos(\Psi + \varphi_{\mathrm{I}}(B, t)) \right|^2
    \label{eq:SI-eq1}
\end{equation}

\begin{equation}
    I_{\mathrm{II}}(B, t) \propto \left|\bm{L}_{\mathrm{II}}(t) \sin(\Psi + \varphi_{\mathrm{II}}(B, t)) \right|^2
    \label{eq:SI-eq2}
\end{equation}
To determine the spin reorientation dynamics from equations (\ref{eq:SI-eq1}) and (\ref{eq:SI-eq2}), a relationship between $\varphi_{\mathrm{I}}(B,t)$ and $\varphi_{\mathrm{II}}(B,t)$ must be established. Here, a possible deviation of the direction of spin reorientation has to be considered.\\

The possible reorientation directions upon optical excitation of $\bm{L}_{\mathrm{II}}$ and $\bm{L}_{\mathrm{I}}$ from their respective equilibrium easy-axes is depicted in Figs. \ref{fig:SI-fig3}C and \ref{fig:SI-fig3}D.
Due to symmetry, the equilibrium easy-axis of the domains $\bm{L}_{\mathrm{I}}$ and $\bm{L}_{\mathrm{II}}$, aligned at low temperatures along the [110] or [-110] axis, respectively (black dotted line) [14], may rotate either towards the [100] or the [010] axis with increasing temperatures, further creating two sub-domains [25], labeled $\bm{L}^+$ and $\bm{L}^-$. Therefore, an optical excitation at low temperatures would similarly rotate the two sub-domains towards their respective high-temperature direction, for example, towards [100] for $\bm{L}_{\mathrm{I}}^+$ and [010] for $\bm{L}_{\mathrm{I}}^-$, depicted schematically by pink arrows.  Both investigated spots might potentially contain a random contribution of either type of sub-domains.\\
To investigate the influence of these sub-domains in deriving $\varphi(t,B)$, we use equations (\ref{eq:SI-eq1}) and (\ref{eq:SI-eq2}) to determine the direction of pump-induced spin rotation at the two domains, obtained from the $I(t)$ data shown in Fig. \ref{fig:SI-fig3}A,B. The $I(t)$ data at $B=0.4$ T in $\Psi_{\mathrm{II}}$ (Fig. \ref{fig:SI-fig3}A) and at $B=0$ T in $\Psi_{\mathrm{I}}$ (Fig. \ref{fig:SI-fig3}B) is insensitive to the spin reorientation dynamics $\varphi(t)$, and serve as a reference for the contributions from the staggered magnetization dynamics ($\propto$ $|\bm{L}(t)|^2$, see Supplementary discussion 2). According to equations (\ref{eq:SI-eq1}) and (\ref{eq:SI-eq2}), any deviation of $I(t)$ with respect to $|\bm{L}(t)|^2$ allows us to infer the reorientation direction arising from $\varphi(t)$. For $\Psi_{\mathrm{II}}$ (equation (\ref{eq:SI-eq2})), comparison of the normalized $I(t)$ at $B=0$ T with the reference ($B=0.4$ T) reveals an increase of $I(t)$ relative to $|\bm{L}_{\mathrm{II}}(t)|^2$. This implies a rotation towards the scattering plane, and thus an anticlockwise rotation of the $\bm{L}_{\mathrm{II}}$ easy-axis upon optical excitation ($\bm{L}_{\mathrm{II}}^-$), and the same holds for the $\bm{L}_{\mathrm{II}}$ spin rotation direction at $B=0.1$ T. On the other hand, for $\Psi_{\mathrm{I}}$ (equation (\ref{eq:SI-eq1})), an increase of $I(t)$ at $B=0.1$ T relative to $|\bm{L}_{\mathrm{I}}(t)|^2$ ($I(t)$ at $B=0$ T) similarly implies a rotation towards the scattering plane, which here corresponds to a clockwise spin rotation. Since $\bm{L}_{\mathrm{I}}$ and $\bm{L}_{\mathrm{II}}$ are expected to exhibit the same field-dependent dynamics, we can conclude that the two observed azimuths show opposite reorientation dynamics, and therefore predominantly realize the sub-domains $\bm{L}_{\mathrm{II}}^-$ and $\bm{L}_{\mathrm{I}}^+$, respectively.\\
Having established that the two magnetic domains contain primary contribution from the $\bm{L}_{\mathrm{I}}^+$ and $\bm{L}_{\mathrm{II}}^-$ subdomains, we can derive a relationship between $\varphi_{\mathrm{I}}(B,t)$ and $\varphi_{\mathrm{II}}(B,t)$ by assuming that $\bm{L}_{\mathrm{I}}^+$ and $\bm{L}_{\mathrm{II}}^-$ are nearly perpendicular in equilibrium at all fields requiring, $\varphi_{\mathrm{I}}(B,0) \simeq \varphi_{\mathrm{II}}(B,0) = \varphi(B,0)$. At zero magnetic field, $\varphi(B,0)$ corresponds to the easy-axis along [110] for $\bm{L}_{\mathrm{I}}^+$, and along [-110] for $\bm{L}_{\mathrm{II}}^-$. Next, we obtain from symmetry that upon optical excitation, $\varphi_{\mathrm{I}}(t)$ decreases by the same amount as the increase in $\varphi_{\mathrm{II}}(t)$ from its equilibrium orientation, expressed through equation (\ref{eq:SI-eq3}).
\begin{equation}
 \varphi_{\mathrm{II}}(B, t) - \varphi(B, 0) = -\left(\varphi_{\mathrm{I}}(B, t) - \varphi(B, 0)\right) 
\label{eq:SI-eq3}
\end{equation}
Substituting the solution of equation (\ref{eq:SI-eq3}) for $\varphi_{\mathrm{II}}(B,t)$ in equation (\ref{eq:SI-eq2}) and dividing it by equation (\ref{eq:SI-eq1}) allows us to determine $\varphi_{\mathrm{II}}(B,t)$ (equation (\ref{eq:SI-eq4})) in terms of known quantities. The equality, $|\bm{L}_{\mathrm{I}}(t)|=|\bm{L}_{\mathrm{II}}(t)|$, results in elimination of the magnetization dynamics (see Fig. 2B).
\begin{equation}
    \tan(\varphi_{\mathrm{II}}(B, t)) = \frac{I_\mathrm{r} \cos(\Psi) - \sin(2\varphi(B, 0) + \Psi)}{I_\mathrm{r} \sin(\Psi) - \cos(2\varphi(B, 0) + \Psi)}
\label{eq:SI-eq4}
\end{equation}
Here, $I_\mathrm{r}$ is defined in equation (\ref{eq:SI-eq5}), and the equilibrium spin orientation $\varphi(B,0)$, is obtained from a boundary condition of equations (\ref{eq:SI-eq3}) and (\ref{eq:SI-eq4}) at delay $t=0$ (equation (\ref{eq:SI-eq6})). Without loss of generality, we set $\Psi=0$.
\begin{equation}
    I_\mathrm{r}(B, t) = \sqrt{I_\mathrm{II}(B, t) / I_\mathrm{I}(B, t)}
\label{eq:SI-eq5}
\end{equation}

\begin{equation}
    \varphi(B, 0) = \tan^{-1} (I_\mathrm{r}(B, 0)) - \Psi
\label{eq:SI-eq6}
\end{equation}
Due to the symmetry requirement of equation (\ref{eq:SI-eq3}), the dynamics of $\varphi_{\mathrm{I}}(B,t)$ contains the same information, and only $\varphi_{\mathrm{II}}(B,t)$ is discussed further in the main text.

\begin{figure}
    \centering
    \includegraphics[width=1\linewidth]{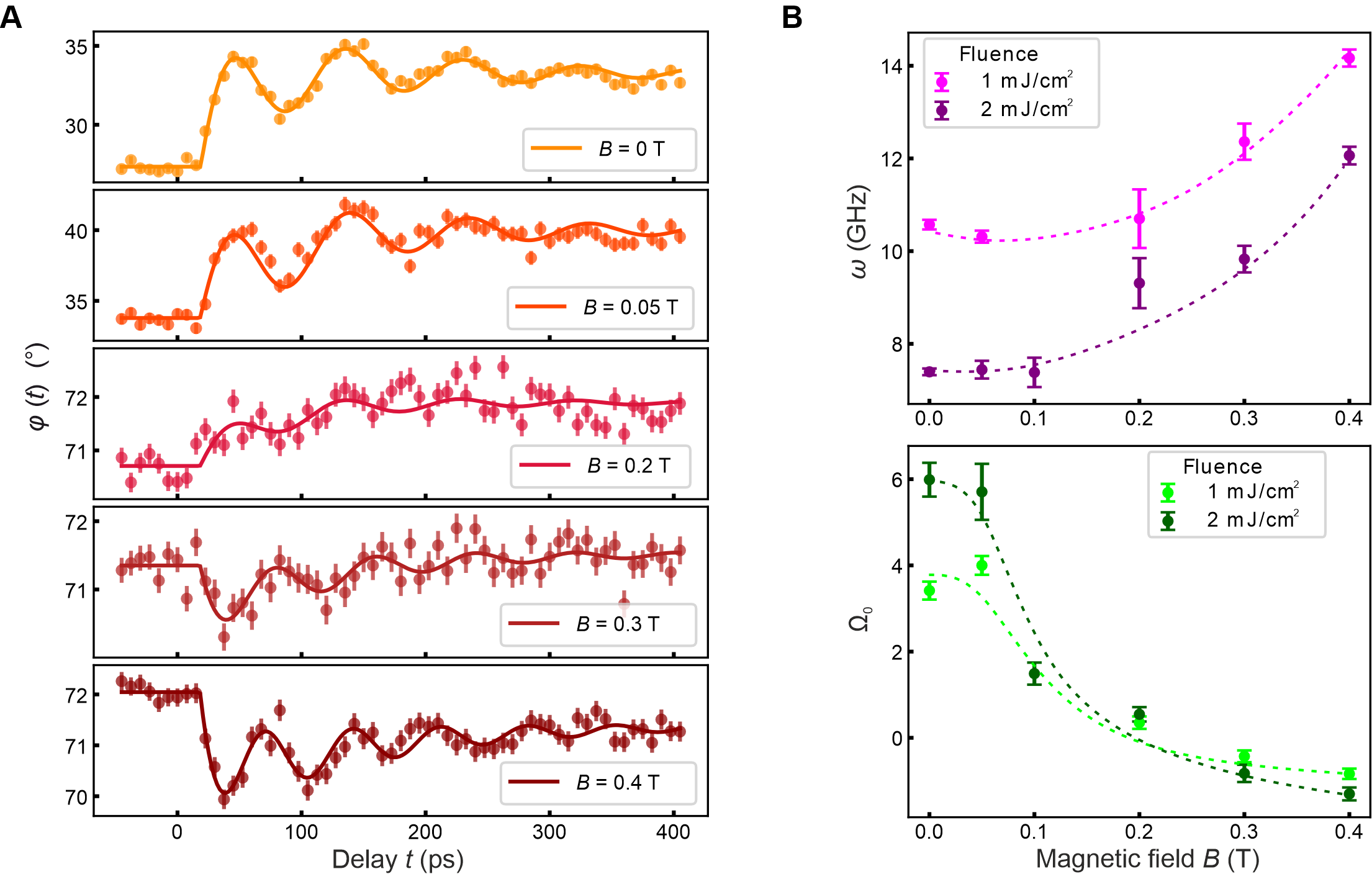}
    \caption{\textbf{Fluence dependence of extracted $\varphi(t)$ dynamics.} \textbf{(A)} Extracted reorientation dynamics for increasing magnetic fields in the SF geometry at incident pump fluence 1mJ/cm$^2$. \textbf{(B)} The fit parameters, $\Omega_0$ and $\omega$, as a function of magnetic field strength for both measured fluences. Data for fluence 2 mJ/cm$^2$ is the same as shown in Fig. 3 of the main text. The dashed lines are guide for the eye.}
    \label{fig:fig4}
\end{figure}

\suppdiscussion{Field-dependent \texorpdfstring{$\varphi(t)$}{phi(t)} at fluence 1 mJ/cm\texorpdfstring{\textsuperscript{2}}{2}}
In addition to the tr-RXD data discussed in the main text (pump fluence 2 mJ/cm$^2$), a limited lower fluence dataset (1 mJ/cm$^2$) was also acquired. The reorientation dynamics $\varphi(t)$ in SF geometry, extracted similar to the higher fluence data using equation (\ref{eq:SI-eq4}), is shown in Fig. \ref{fig:fig4}A, along with the frequency ($\omega$) and amplitude ($\Omega_0$) of the coherent oscillations (Fig. \ref{fig:fig4}B). Due to limited data availability, in calculating $\varphi(t)$, non-oscillating $I(t)$ at certain fields is reused for other fields. In particular, $I_{\Psi_{\mathrm{I}}}(t)$ at $B=0$ T is reused for the $B=0.05$ T case and $I_{\Psi_{\mathrm{II}}}(t)$ for $B=0.2$ T is reused for the fields $B=0.1$ T, 0.3 T and 0.4 T. Since the non-oscillating $I(t)$ is independent of the strength of magnetic field (Supplementary Discussion 2), reusing this data does not affect the results significantly. The fit parameters for the higher fluence (Fig. 3B, main text), which follow the same trend, are also plotted for comparison. Notably, the field-independent ($B=0$) value of $\omega$ at both the fluence is consistent with the previously reported values [14].

\end{document}